\documentclass[]{pasj02} 
\usepackage[switch,mathlines]{lineno} 
\makeatletter
\IfFormatAtLeastTF{2025-06-01}{%
  \RemoveFromHook{build/column/before}[lineno]
  \AddToHook{build/column/after}[pasj-lineno-columns]{%
    \if@twocolumn
      \setbox\@outputbox\vbox{%
        \boxmaxdepth\@maxdepth
        \protected@write\@auxout{}{%
          \string\def\string\@LN@column{\if@firstcolumn1\else2\fi}%
        }%
        \box\@outputbox
      }%
    \fi
  }%
}{}
\makeatother

\usepackage{physics,siunitx}
\usepackage{url}
\usepackage{caption}
\usepackage{xparse}
\NewDocumentCommand{\err}{m m o}{%
  \ensuremath{%
    \IfNoValueTF{#3}%
      {#1 \pm #2}
      {#1^{+#2}_{-#3}}
  }%
}

\jyear{2026}
\Received{}
\Accepted{}

\begin{document} 

\title{XRISM/Resolve spectroscopy of the black hole X-ray binary GS 1354--645 during its 2026 outburst: Possible Fe K Absorption Features}

\author{
 Daiki \textsc{Miura},\altaffilmark{1,2}\altemailmark\orcid{0009-0009-0439-1866} \email{dikmur0611@g.ecc.u-tokyo.ac.jp} 
 Jon \textsc{M. Miller},\altaffilmark{3}\orcid{0000-0003-2869-7682}
 Missagh \textsc{Mehdipour},\altaffilmark{3}\orcid{0000-0002-4992-4664}
 Xin \textsc{Xiang},\altaffilmark{3}\orcid{0000-0002-7129-4654}
 and 
 Hiroya \textsc{Yamaguchi}\altaffilmark{2,1}\orcid{0000-0002-5092-6085}
}

\altaffiltext{1}{Department of Physics, Graduate School of Science, The University of Tokyo, 7-3-1 Hongo, Bunkyo-ku, Tokyo 113-0033, Japan}
\altaffiltext{2}{Institute of Space and Astronautical Science (ISAS), Japan Aerospace Exploration Agency (JAXA), 3-1-1 Yoshinodai, Chuo-ku, Sagamihara, Kanagawa 252-5210, Japan}
\altaffiltext{3}{Department of Astronomy, University of Michigan, 1085 S University Avenue, Ann Arbor, MI 48109, USA}



\maketitle

\begin{abstract}
We report on the observation of the black hole X-ray binary GS 1354--645 with XRISM during its 2026 outburst. During the observation, the source was in the hard-intermediate state, exhibiting a power-law-dominated spectrum with relativistic disk-reflection features similar to those seen in previous outbursts. The spectrum softened during the first half of the observation and then remained stable during the latter half. Time-resolved Resolve spectra show possible, variable absorption features in the Fe K band, with look-elsewhere-effect-corrected significances of $2.0\sigma$ and $1.9\sigma$ in the first and second halves of the observation, respectively. Because the line identification is not unique, we consider multiple interpretations involving Fe \textsc{xxv} He$\alpha$ and Fe \textsc{xxvi} Ly$\alpha$, including blueshifted absorption from highly ionized fast outflows and redshifted absorption that may arise from inflow or gravitational redshift. If confirmed, these features would constrain the dynamical properties of highly ionized plasma in the accretion disk environment during the early hard-intermediate phase of the outburst.
\end{abstract}


\section{Introduction} \label{sec:introduction}

GS 1354--645 is a low-mass X-ray binary (LMXB) hosting a dynamically confirmed black hole of mass $\geq 7.6~M_\odot$ \citep{casares2009} and a low-mass companion star. The source was discovered in 1987 by the All Sky Monitor (ASM) onboard Ginga during an outburst \citep{kitamoto1990}. Since then, the source has exhibited several outbursts, including those in 1997 (e.g., \cite{revnivtsev2000,brocksopp2001a}) and 2015 (e.g., \cite{stiele2016,el-batal2016}). Although \citet{saraswati2025a} reported an outburst in 2019 based on MAXI/GSC data, the MAXI team notes that this event was caused by contamination from the nearby transient MAXI J1348--630\footnote{MAXI light curves/GS 1354--64: \url{https://maxi.riken.jp/star_data/J1358-647/J1358-647.html}}. The distance to the source remains uncertain. \citet{casares2009} placed a lower limit of $\SI{25}{kpc}$ based on spectroscopy of the companion star, whereas \citet{reynolds2011} reported a distance of $\sim\SI{15}{kpc}$ assuming a different extinction. In contrast, \citet{gandhi2019} estimated a much smaller distance of $0.7^{+3.4}_{-0.3}\,\si{kpc}$ from Gaia Data Release 2 parallax measurements.

\begin{figure*}[t]
     \begin{tabular}{cc}
          \begin{minipage}{0.49\linewidth}
               \centering
               \includegraphics[width=\linewidth]{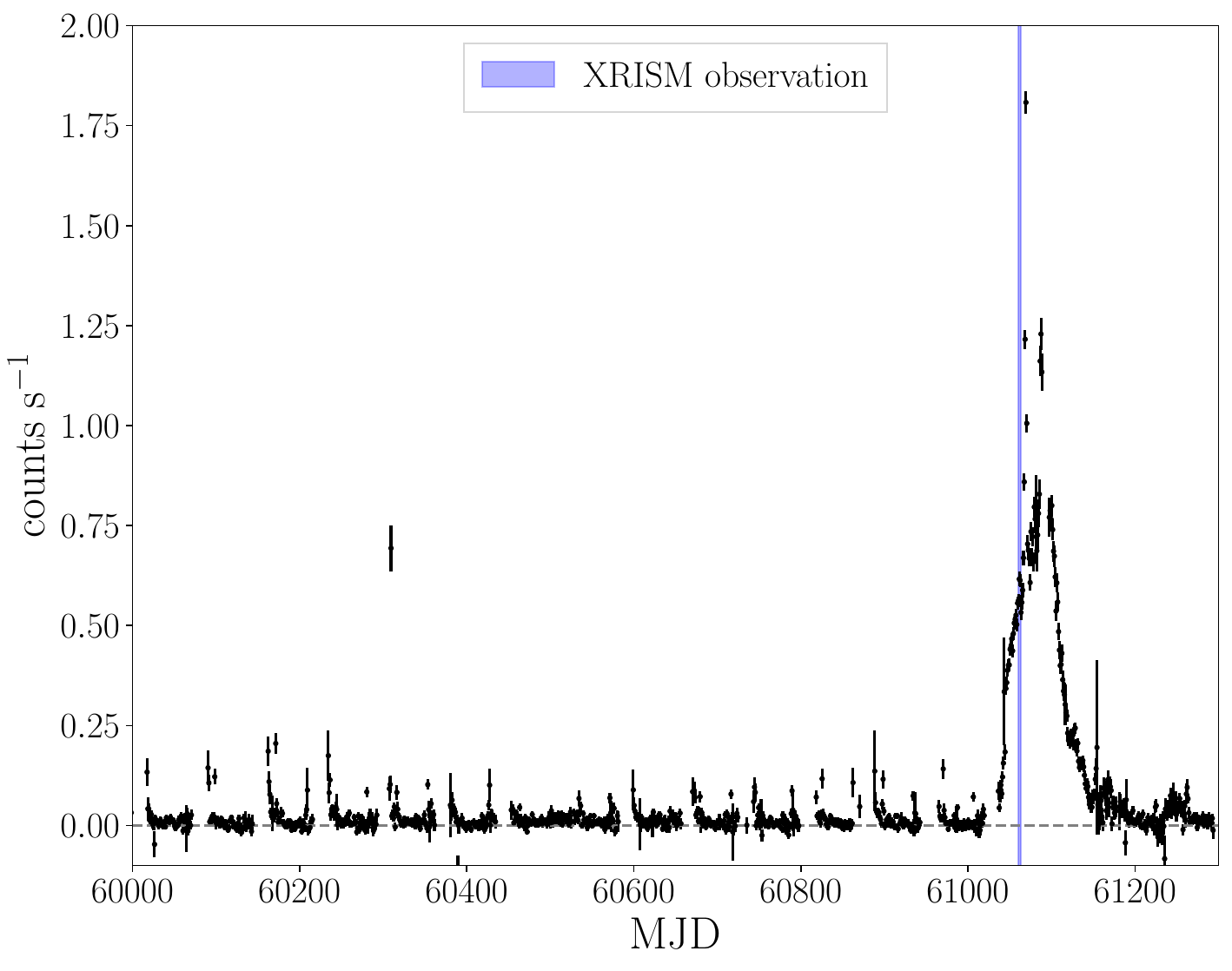}
          \end{minipage}
          \begin{minipage}{0.49\linewidth}
               \centering
               \includegraphics[width=\linewidth]{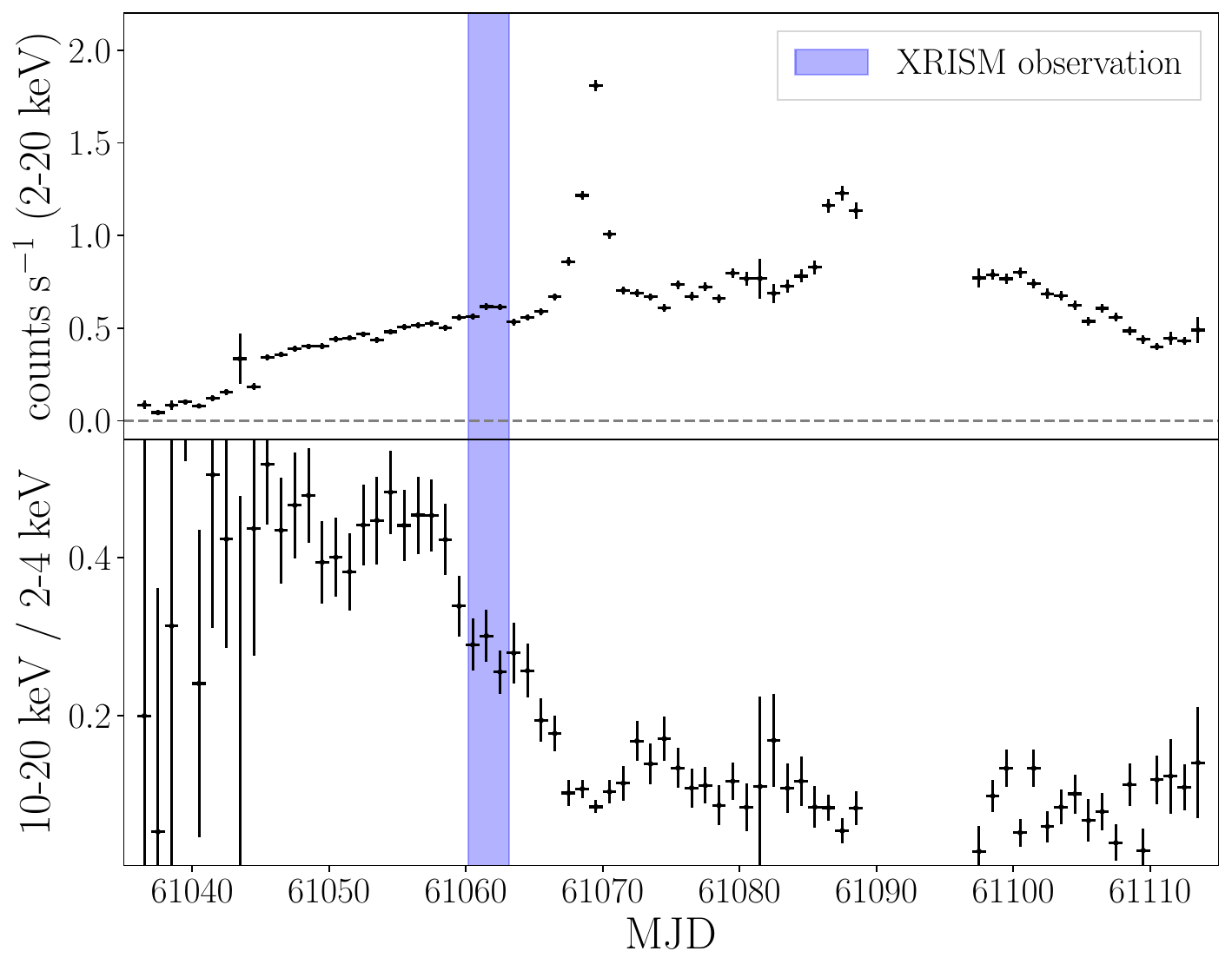}
          \end{minipage}
     \end{tabular}
     \caption{
          (Left) Long-term (MJD 60000-61300) MAXI/GSC $2\text{--}\SI{20}{keV}$ X-ray light curve. (Right top) Zoomed-in light curve around the XRISM observation period. (Right bottom) Hardness ratio between $10\text{--}\SI{20}{keV}$ and $2\text{--}\SI{4}{keV}$. The blue-shaded regions indicate the XRISM observation period. {Alt text: Two-panel figure showing the long-term X-ray light curve of GS 1354--645. The left panel shows the $2\text{--}\SI{20}{keV}$ count rate over a long time span. The right panel zooms in on the period around the XRISM observation, showing the count rate and hardness ratio ($10\text{--}\SI{20}{keV}$ divided by $2\text{--}\SI{4}{keV}$) over time. The blue-shaded region indicates the XRISM observation period.}
     }
     \label{fig:maxi_lc_hr}
\end{figure*}

It is known that GS 1354--645 often maintains a hard X-ray spectrum during its outbursts (e.g., \cite{brocksopp2001a}), unlike recurrent transient black hole X-ray binaries such as GX 339--4 and 4U 1630--472, which often show multiple spectral states. Similar outbursts with hard X-ray spectra have also been observed in other black hole X-ray binaries including GRO J1719--24 (e.g., \cite{hooft1996}), GRO J0422+32 (e.g., \cite{hooft1999}), and XTE J1118+480 (e.g., \cite{wood2000}). \citet{revnivtsev2000} found a disk reflection feature in RXTE spectra of the source during the 1997 outburst, followed by \citet{el-batal2016} who presented a detailed spectral analysis of NuSTAR data taken during the 2015 outburst. They reported a high black hole spin of $a \geq 0.98$ and a high inclination angle of $i = \ang{75}$. \citet{draghis2024} revisited the same NuSTAR data and reported a lower spin of $a = 0.63\text{--}0.95$ and a lower inclination angle of $i = \ang{37}\text{--}\ang{58}$, demonstrating that the inferred black hole parameters are not yet well constrained.

Most recently, the source underwent another outburst in 2025--2026, which was extensively observed by several X-ray missions, including MAXI, NuSTAR, Insight-HXMT, IXPE, and XRISM. Spectropolarimetric analysis of the IXPE and NuSTAR data suggested that the source retained a strong coronal component during the transitional period \citep{ravi2026}. Monitoring observations with NuSTAR and Insight-HXMT revealed the evolution of the low-frequency quasi-periodic oscillations (LFQPOs), while broadband spectral modeling supported the presence of a nearly maximally spinning black hole of $a \sim 0.998$ viewed at a high inclination angle of $i\sim\ang{63}$--$\ang{70}$ \citep{debnath2026b}. Furthermore, spectroscopic analysis of the XRISM and NuSTAR observations also favored a rapidly spinning black hole, although the inferred inclination angle was found to depend on the adopted reflection model \citep{liu2026a}. \citet{chatterjee2026} investigated the evolution of the accretion flow during the outburst through broadband spectral, timing, and polarimetric analyses. They also reported an absorption feature at approximately $\SI{7.3}{keV}$ in the NuSTAR spectra, which they interpreted as Fe \textsc{xxvi} absorption from a highly ionized disk wind.

Observations of black hole X-ray binaries with current X-ray missions have shown that disk winds are most commonly detected in spectrally soft, disk-dominated states and preferentially in systems with high inclination angles, where the accretion disk is viewed close to edge-on (e.g., \cite{miller2008, neilsen2009, ponti2012}). These observational trends indicate that disk winds have an equatorial geometry, confined to the region just above the disk plane. 

A key open question is when disk winds are initially launched and when they disappear during spectral state transitions. Addressing this question provides a direct probe of the physical mechanisms governing their formation and suppression, as spectral state transitions are accompanied by fundamental changes in the structure of the accretion flow and its radiative environment. However, the apparent preference of X-ray disk winds for the soft states may reflect observational biases rather than an intrinsic absence of disk winds in spectrally hard states. In particular, winds in these states may be fast, broad, and weak, making them difficult to detect with the limited energy resolution of current X-ray CCDs or the limited effective area of grating spectrometers (e.g., \cite{higginbottom2020}). Indeed, disk winds have been detected in optical spectroscopy during the hard state in several systems (e.g., \cite{munoz-darias2019}). In addition, X-ray absorption lines potentially associated with disk winds have been reported during the hard state of MAXI J1348--630 in outburst \citep{chakraborty2021}.

With the advent of the X-ray microcalorimeter (Resolve; \cite{ishisaki2025,kelley2025}) onboard the X-Ray Imaging and Spectroscopy Mission (XRISM; \cite{tashiro2025}), the capability to detect and characterize disk winds in the Fe K band has been substantially enhanced, owing to its high energy resolution ($\SI{4.5}{eV}$ at $\SI{6}{keV}$; \cite{porter2024}) and sufficient effective area. This advance enables more sensitive searches for fast, broad, and weak disk winds that may have been observationally hidden, particularly in spectrally hard states. GS 1354--645 is likely to have a high inclination angle and often exhibits a hard power-law-dominated X-ray spectrum during an outburst. It is therefore an ideal target for investigating the presence and evolution of disk winds during these phases.

In this study, we present XRISM/Resolve spectroscopy of GS 1354--645 during its 2026 outburst. Our main focus is to search for disk winds and to investigate the spectral evolution during the outburst. Details of the observation and data reduction are described in \S\ref{sec:observation}. The analysis and results are presented in \S\ref{sec:analysis}, followed by a discussion in \S\ref{sec:discussion}. Finally, we conclude this study in \S\ref{sec:conclusion}. Throughout this paper, we adopt a black hole mass of $M=\SI{10}{M_\odot}$ and a source distance of $d=\SI{10}{kpc}$ unless otherwise stated.

\section{Observation and Data Reduction}\label{sec:observation}

Figure \ref{fig:maxi_lc_hr} shows the long-term X-ray light curve of GS 1354--645 and its hardness ratio obtained with MAXI/GSC in $2\text{--}\SI{20}{keV}$. The source exhibited an outburst in January 2026. The XRISM observation (ObsID: 902002010) was performed during the outburst rise phase (shown as the blue-shaded region in Figure \ref{fig:maxi_lc_hr}) as a generic ToO target. The observation started at 03:38:04 UT on 2026 January 20 and ended at 04:01:04 UT on 2026 January 23. The duration of the observation was $\sim \SI{250}{ks}$. 

In this work, we focus on the analysis of the Resolve data. The bandpass is limited to above $\sim \SI{1.7}{keV}$ because the gate valve has not yet opened \citep{midooka2021}. Good time intervals were defined by excluding periods of Earth occultation, South Atlantic Anomaly (SAA) passages, and recycling operations of the adiabatic demagnetization refrigerator. The filter wheel was rotated to illuminate the microcalorimeter array with the $^{55}\mathrm{Fe}$ sources for gain tracking calibrations at the beginning, the middle, and the end of the observation. Except for these calibration periods, the filter wheel was set to the "open" position throughout the observation. For the data reduction, we followed the standard procedures described in the XRISM Quick-Start Guide v.3.2 with HEASoft version 6.36 and calibration database (CALDB) version 12 (v250915). The effective exposure time after the screening was $\sim \SI{130}{ks}$, meaning that the observation efficiency was 0.52. The spectrum was extracted from high primary (Hp) grade events from all pixels except for the calibration pixel (pixel 12) and pixel 27, the latter of which was excluded because of known calibration issues. No background subtraction was performed because a background spectrum cannot be extracted from Resolve observations owing to the lack of a source-free region within the field of view. Although the source is located near the Galactic plane, the source emission is sufficiently bright that any contribution from the Galactic diffuse emission is expected to be insignificant.

\begin{figure}[t]
     \includegraphics[width=\linewidth]{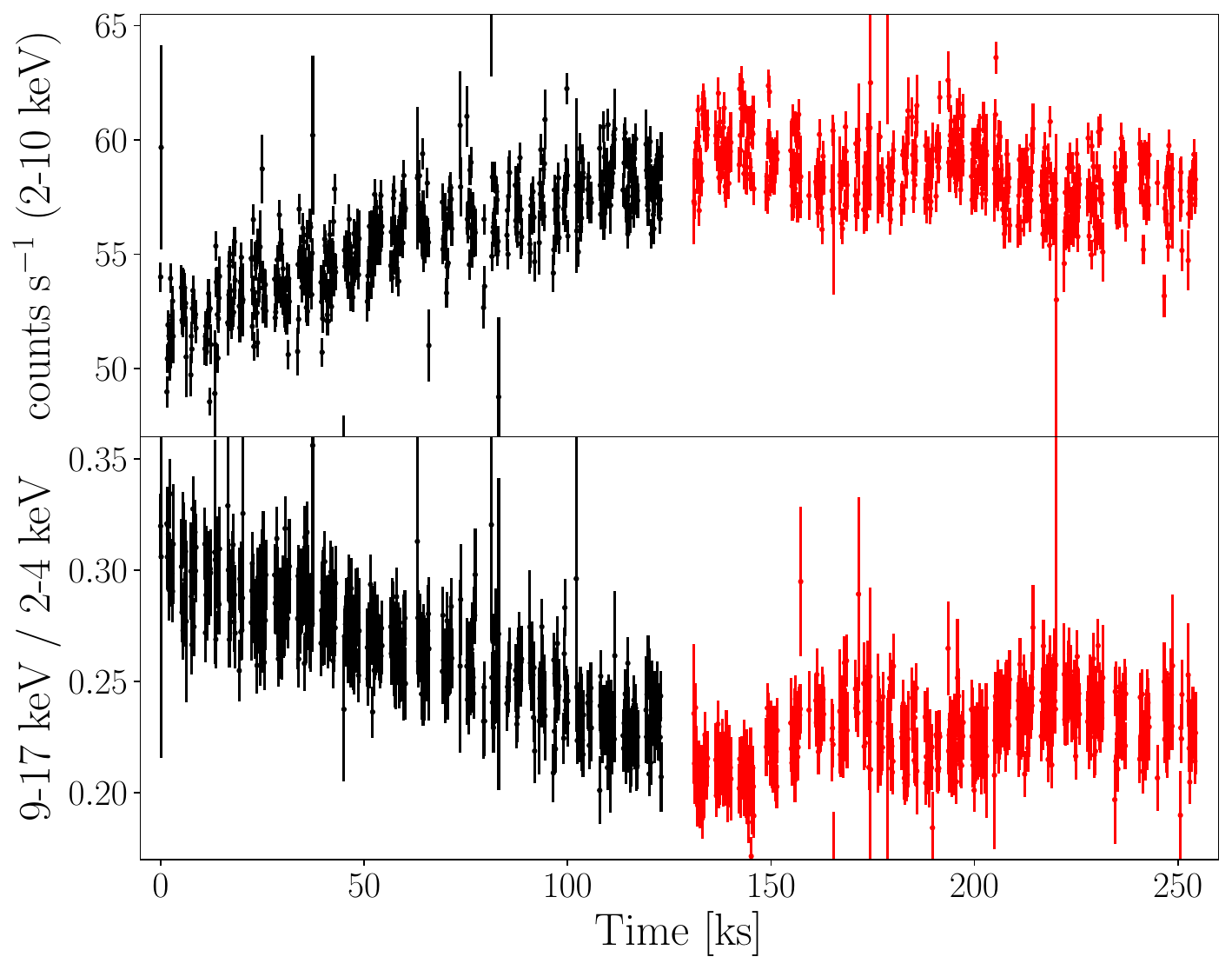}
     \caption{
          (Top) Resolve light curve in $2.0\text{--}\SI{10.0}{keV}$ during the observation. The black and red points indicate the rising and steady phases, respectively. (Bottom) Hardness ratio between $9\text{--}\SI{17}{keV}$ and $2.0\text{--}\SI{4.0}{keV}$. {Alt text: Time-series plot of X-ray observations over approximately 250 kiloseconds. The upper panel shows the $2.0\text{--}\SI{10.0}{keV}$ count rate fluctuating between about 50 and 65 counts per second, with moderate variability. The lower panel shows the hardness ratio ($9\text{--}\SI{17}{keV}$ divided by $2.0\text{--}\SI{4.0}{keV}$), varying between roughly 0.20 and 0.35 over the same period. The hardness ratio generally decreases when the count rate increases and rises when the count rate decreases.}
     }
     \label{fig:resolve_lc_hr}
\end{figure}

For bright sources like GS 1354--645, the Hp fraction varies from pixel-to-pixel. In that case, the usual method of generating the Redistribution Matrix File (RMF) and Ancillary Response File (ARF) is not appropriate. In this work, therefore, combined RMF and ARF files (RSP files) were generated using {\tt rslmkrsp} so that the effective areas for each pixel correctly account for the pixel-dependent grade fractions. In addition, since the Hp fraction can vary with time when the source flux changes like in this observation (Figure \ref{fig:resolve_lc_hr}), we generated separate RSP files for the rising and steady phases for time-resolved spectroscopy (see \S\ref{sec:analysis}).

Part of the effective area is absorbed into the Redistribution Matrix File (RMF) normalization, since accurate modeling of a Resolve Hp spectrum requires a correct estimate of the Hp fraction. However, Resolve data are known to suffer from branching ratio anomalies and from an energy-dependent fraction of low secondary (Ls) events that are not associated with the source (see "Things to watch out for with XRISM data processing and analysis (TTWOF)")\footnote{Things to watch out for with XRISM data processing and analysis (TTWOF): \url{https://heasarc.gsfc.nasa.gov/docs/xrism/analysis/ttwof/index.html}}. This prevents a reliable determination of the true Hp fraction. Since we cannot assume that all Ls events are false for bright sources and the number of false Ls events cannot currently be quantified, we calculated two response files assuming two extreme cases: (1) all Ls events are true, corresponding to the upper limit on the effective area, and (2) all Ls events are false, corresponding to the lower limit. The choice of the response file affects the absolute flux and the spectral shape to some extent. We confirmed that the spectral parameters obtained in this work do not change significantly within the uncertainties when using either response file. Hereafter, we show the results obtained with the response file assuming that all Ls events are false.

\section{Analysis and Results} \label{sec:analysis}

\subsection{Light curve} \label{subsec:lightcurve}

Figure \ref{fig:resolve_lc_hr} shows the Resolve light curve ($2.0\text{--}\SI{10.0}{keV}$) and hardness ratio ($9\text{--}\SI{17}{keV}$ / $2.0\text{--}\SI{4.0}{keV}$) during the observation. The count rate gradually increased in the first half of the observation (shown in black) and then remained almost constant in the latter half (shown in red). The hardness ratio showed the opposite trend, i.e., it decreased in the first half and then remained almost constant. We hereafter refer to the first and latter halves of the observation as the "rising" and "steady" phases, respectively.

\subsection{Spectral analysis} \label{subsec:spectral}

\begin{figure}[t]
     \includegraphics[width=\linewidth]{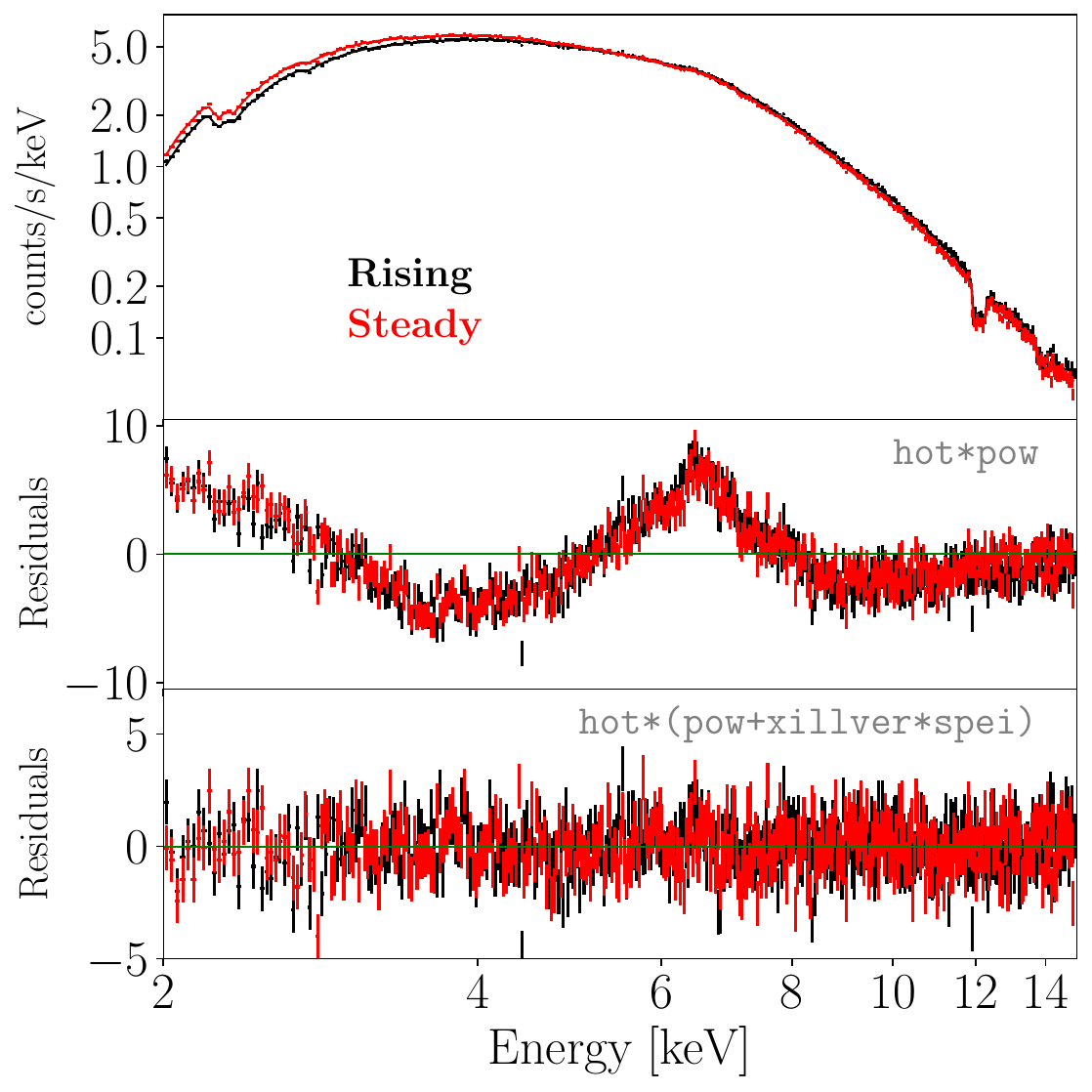}
     \caption{
          (Top) Resolve spectra of GS 1354--645 for the rising (black) and steady (red) phases overlaid with the best-fit {\tt hot*(pow+xillver*spei)} model. The spectra are rebinned for visualization purposes. (Middle) (data - model) / error for the {\tt hot*pow} model. (Bottom) (data - model) / error for the {\tt hot*(pow+xillver*spei)} model. {Alt text: Three-panel X-ray spectral figure. The top panel shows two overlaid spectra, labeled Rising (black) and Steady (red), plotted as count rate per unit energy versus energy. The middle and bottom panels show residuals as a function of energy. All panels share the same energy axis spanning $2.0\text{--}\SI{15.0}{keV}$.}
     }
     \label{fig:spectra_broadband}
\end{figure}

To investigate the spectral evolution during the outburst, we extract spectra for the rising and steady phases separately. The top panel of Figure \ref{fig:spectra_broadband} shows the spectra for the rising (black) and steady (red) phases, confirming the softer spectrum in the steady phase expected from the behavior of the hardness ratio in Figure \ref{fig:resolve_lc_hr}.

For more quantitative studies, we conduct spectral fitting of the spectra. The spectra are analyzed using SPEX version 3.08.02 \citep{kaastra1996}, minimizing the C-statistics \citep{cash1979}. The spectra are binned using the optimal binning method \citep{kaastra2016a} before fitting. The errors quoted in the text and table represent a 1$\sigma$ confidence level unless otherwise stated. We use the energy band of $2.0\text{--}\SI{15.0}{keV}$ for the spectral analysis.

\subsubsection{Broadband} \label{subsubsec:broadband}

We start with a simple model consisting of a multi-color disk blackbody ({\tt dbb} in SPEX) and a power law component ({\tt pow} in SPEX) multiplied by interstellar absorption ({\tt hot} in SPEX). The temperature of the {\tt hot} component is fixed to $\SI{e-6}{keV}$ to model the neutral absorption. The solar abundances of \citet{lodders2009} are adopted. The hydrogen column density for the Galactic absorption is fixed at $N_{\rm H} = \SI{7e21}{cm^{-2}}$ following \citet{el-batal2016}.

Since an initial fit indicated that the {\tt dbb} component was not statistically required, we excluded this component from the subsequent analysis. This may be because the disk emission is relatively weak and contributes primarily below (\SI{2}{keV}), outside the energy range used for the Resolve analysis. The total model is therefore expressed as {\tt hot*pow}. The middle panel of Figure \ref{fig:spectra_broadband} shows the residuals of the fit with this model. An excess around $\sim \SI{6.4}{keV}$ is clearly seen in both spectra, indicating the presence of a disk reflection component.

We then add a disk reflection component to the model. We use {\tt xillver} \citep{garcia2013} convolved with the relativistic blurring kernel ({\tt spei} in SPEX) to model the disk reflection. In {\tt spei}, the emissivity profile of the disk is given as $J\propto r^{-q}$ between the inner radius $R_{\rm in}$ and the break radius $R_{\rm break}$, and $J\propto r^{-(q+dq)}$ between $R_{\rm break}$ and the outer radius $R_{\rm out}$. The outer radius is fixed to $R_{\rm out} = 1000~GM/c^2$ here. Initial fit indicated that the inner emissivity is $q \gtrsim 9$. Since such a steep emissivity profile is only expected for rapidly spinning black holes, we restrict the break radius to within a few gravitational radii. As a representative scale, we adopt the innermost stable circular orbit (ISCO) for a non-spinning black hole, requiring $R_{\rm break} < 6~GM/c^2$ \citep{wilkins2012}. For a physically plausible corona that is connected to the disk and governed by the gravitational potential, the emissivity is expected to decrease with radius. Therefore, we impose the constraint $q > 0$, while the positivity of the outer emissivity index $q + dq$ is evaluated after the fit. Other parameters of {\tt xillver*spei} component include the iron abundance of the material in the disk $A_{\rm Fe}$, the ionization parameter of the disk $\log\xi$, the high-energy cutoff of the illuminating power law $E_{\rm cut}$, the spin of the black hole $a$, the inclination angle $i$, and the normalization. The photon index of the {\tt xillver} component is linked to that of the {\tt pow} component. Under the assumption that the inclination angle $i$ and the iron abundance $A_{\rm Fe}$ remain constant during the outburst, we performed a simultaneous fit by linking these parameters between the two spectra, while allowing other parameters to vary independently. The total model is expressed as {\tt hot*(pow+xillver*spei)}. The inclusion of this disk reflection component significantly improves the fit, yielding a $C$-statistic of $8803.67$ for $8667$ degrees of freedom (d.o.f). The top panel of Figure \ref{fig:spectra_broadband} shows the spectra overlaid with the best-fit model, while the bottom panel shows the residuals of the fit. Both spectra are well fitted with the model, and the excess around $\sim \SI{6.4}{keV}$ is successfully accounted for by the disk reflection component. The best-fit parameters of the continuum and the reflection component are summarized in Table \ref{tab:parameters}. The parameters of the reflection component are overall consistent between the two phases and with previously reported values in \citet{el-batal2016}, including an almost maximal spin of $a \lesssim 1$ and a high inclination angle of $i \approx \ang{73}$. It should be noted that the inferred inclination angle is highly model-dependent. \citet{liu2026a} applied several different models and obtained a high inclination when using the same model as adopted in this work, whereas low inclinations were obtained with other models.

\begin{table*}
\caption{Best-fit Model Parameters}
\label{tab:parameters}
\centering
\small

\begin{tabular}{lcc cc}
\hline
& \multicolumn{2}{c}{Without absorption}
& \multicolumn{2}{c}{Photoionization} \\
\cline{2-3}\cline{4-5}

&
&
& \multicolumn{2}{c}{Case 1} \\

&
&
& Rising & Steady \\

Parameter
& Rising & Steady
& Fe \textsc{xxv} & Fe \textsc{xxv} \\
\hline

\textit{Power-law} (\texttt{pow})
& & & & \\

$\Gamma$
& \err{1.968}{0.002}[0.005]
& \err{2.1271}{0.0004}[0.01]
& \err{1.972}{0.008}[0.009]
& \err{2.131}{0.01}[0.009] \\

Norm.~$(\SI{e45}{ph.s^{-1}.keV^{-1}})$
& \err{37}{1}[3]
& \err{52.3}{0.2}
& \err{39}{7}[5]
& \err{60}{5} \\

\hline
\textit{Disk reflection} (\texttt{xillver*spei})
& & & & \\

$A_{\rm Fe}$
& \multicolumn{2}{c}{\err{0.601}{0.004}}
& \multicolumn{2}{c}{\err{0.62}{0.09}[0.04]} \\

$\log \xi~(\si{erg.cm.s^{-1}})$
& \err{2.67}{0.03}[0.04]
& \err{2.7623}{0.0003}[0.003]
& \err{2.64}{0.06}[0.08]
& \err{2.753}{0.01}[0.009] \\

$E_{\rm cut}~(\si{keV})$
& \err{25.2}{0.3}
& \err{36.0}{0.3}
& \err{26}{2}[3]
& \err{36}{4}[3] \\

$R_{\rm in}~(GM/c^2)$
& \ensuremath{\left.1.234^{+0.002}_{\mathrm{p}}\right.^{\ddagger}}
& \err{1.243}{0.005}[0.007]
& \ensuremath{\left.1.234^{+0.007}_{\mathrm{p}}\right.^{\ddagger}}
& \err{1.243}{0.005}[0.009] \\

$a$
& \ensuremath{\left.0.9982^{\mathrm{p}}_{-0.0003}\right.^{\ddagger}}
& \ensuremath{\left.0.9982^{\mathrm{p}}_{-0.0003}\right.^{\ddagger}}
& \ensuremath{\left.0.9982^{\mathrm{p}}_{-0.0002}\right.^{\ddagger}}
& \ensuremath{\left.0.9982^{\mathrm{p}}_{-0.0004}\right.^{\ddagger}} \\

$i~(\deg)$
& \multicolumn{2}{c}{\err{73.18}{0.02}}
& \multicolumn{2}{c}{\err{73.2}{0.2}[0.4]} \\

$q$
& \ensuremath{\left.10^{\mathrm{p}}_{-0.007}\right.^{\ddagger}}
& \err{9.846}{0.007}
& \ensuremath{\left.10^{\mathrm{p}}_{-0.4}\right.^{\ddagger}}
& \ensuremath{\left.10^{\mathrm{p}}_{-0.2}\right.^{\ddagger}} \\

$dq$
& \err{-8.68}{0.09}[0.03]
& \err{-8.9}{0.1}[0.3]
& \err{-8.5}{0.1}[0.2]
& \err{-8.6}{0.1}[0.2] \\

$R_{\rm break}~(GM/c^2)$
& \err{3.57}{0.02}
& \err{4.73}{0.02}
& \err{3.6}{0.4}[0.2]
& \err{3.7}{0.4}[0.3] \\

Norm.~$\times \num{e-3}$
& \err{3.56}{0.4}[0.09]
& \err{3.153}{0.006}[0.008]
& \err{3.4}{0.5}[0.3]
& \err{3.1}{0.2} \\

\hline
\textit{Photoionized absorption} (\texttt{pion})
& & & & \\

$N_{\rm H}~(\SI{e22}{cm^{-2}})$
& -- & --
& \err{0.16}{0.08}[0.05]
& \err{0.15}{0.04}[0.03] \\

$\log \xi~(\si{erg.cm.s^{-1}})$
& -- & --
& \err{3.6}{0.2}
& \err{3.5}{0.3}[0.1] \\

$\sigma_v~(\si{km.s^{-1}})$
& -- & --
& \err{900}{400}[200]
& \err{800}{400}[200] \\

$v_z~(\si{km.s^{-1}})$
& -- & --
& \err{-5300}{300}[400]
& \err{-20200}{500}[400] \\

$\Delta{\rm AIC}$
& -- & --
& $-9.2$ & $-12.9$ \\

\hline

$C$-statistics / d.o.f
& \multicolumn{2}{c}{8803.67 / 8667}
& \multicolumn{2}{c}{8763.68 / 8659} \\

\hline
\end{tabular}
\vspace{2mm}
\parbox{\textwidth}{\footnotesize
$^{\ddagger}$ $\mathrm{p}$ indicates that the parameter is pegged at its upper or lower limit and replaces the uncertainty on that side.
}
\end{table*}

\begin{table*}
\ContinuedFloat
\caption{(continued)}
\label{tab:parameters_cont}
\centering
\small

\begin{tabular}{cc cc cc}
\hline
\multicolumn{6}{c}{Photoionization} \\
\cline{1-6}

\multicolumn{2}{c}{Case 2}
& \multicolumn{2}{c}{Case 3}
& \multicolumn{2}{c}{Case 4} \\

Rising & Steady
& Rising & Steady
& Rising & Steady \\

Fe \textsc{xxv} & Fe \textsc{xxvi}
& Fe \textsc{xxvi} & Fe \textsc{xxv}
& Fe \textsc{xxvi} & Fe \textsc{xxvi} \\
\hline

& & & & & \\

\err{1.971}{0.008}
& \err{2.128}{0.01}[0.009]
& \err{1.966}{0.009}[0.008] & \err{2.126}{0.1}[0.009]
& \err{1.970}{0.009}[0.008] & \err{2.129}{0.01}[0.009] \\

\err{39}{6}[5]
& \err{59}{5}
& \err{35}{7}[5]$^\dagger$ & \err{55}{5}
& \err{39}{7}[6]$^\dagger$ & \err{56}{5} \\

\hline

& & & & & \\

\multicolumn{2}{c}{\err{0.61}{0.07}[0.03]}
& \multicolumn{2}{c}{\err{0.60}{0.09}[0.03]}
& \multicolumn{2}{c}{\err{0.61}{0.06}[0.03]} \\

\err{2.63}{0.07}
& \err{2.76}{0.02}
& \err{2.67}{0.03}[0.08] & \err{2.76}{0.02}
& \err{2.65}{0.05}[0.08] & \err{2.76}{0.02} \\

\err{26}{2}[3]
& \err{36}{4}[3]
& \err{26}{2}[3] & \err{37}{4}[3]
& \err{26}{2}[3] & \err{37}{4}[3] \\

\ensuremath{\left.1.234^{+0.006}_{\mathrm{p}}\right.^{\ddagger}}
& \err{1.243}{0.006}[0.009]
& \ensuremath{\left.1.234^{+0.008}_{\mathrm{p}}\right.^{\ddagger}} & \err{1.243}{0.006}[0.009]
& \ensuremath{\left.1.234^{+0.006}_{\mathrm{p}}\right.^{\ddagger}} & \ensuremath{\left.1.234^{+0.02}_{\mathrm{p}}\right.^{\ddagger}} \\

\ensuremath{\left.0.9982^{\mathrm{p}}_{-0.0002}\right.^{\ddagger}}
& \ensuremath{\left.0.9982^{\mathrm{p}}_{-0.0004}\right.^{\ddagger}}
& \ensuremath{\left.0.9982^{\mathrm{p}}_{-0.0003}\right.^{\ddagger}} & \ensuremath{\left.0.9982^{\mathrm{p}}_{-0.0004}\right.^{\ddagger}}
& \ensuremath{\left.0.9982^{\mathrm{p}}_{-0.0002}\right.^{\ddagger}} & \ensuremath{\left.0.9982^{\mathrm{p}}_{-0.0004}\right.^{\ddagger}} \\

\multicolumn{2}{c}{\err{73.1}{0.4}}
& \multicolumn{2}{c}{\err{73.1}{0.4}}
& \multicolumn{2}{c}{\err{73.2}{0.2}[0.4]} \\

\ensuremath{\left.10^{\mathrm{p}}_{-0.5}\right.^{\ddagger}}
& \ensuremath{\left.10^{\mathrm{p}}_{-0.3}\right.^{\ddagger}}
& \ensuremath{\left.10^{\mathrm{p}}_{-0.5}\right.^{\ddagger}} & \ensuremath{\left.10^{\mathrm{p}}_{-0.2}\right.^{\ddagger}}
& \ensuremath{\left.10^{\mathrm{p}}_{-0.4}\right.^{\ddagger}} & \ensuremath{\left.10^{\mathrm{p}}_{-0.2}\right.^{\ddagger}} \\

\err{-8.5}{0.1}[0.2]
& \err{-8.6}{0.1}[0.2]
& \err{-8.5}{0.1}[0.2] & \err{-8.6}{0.1}[0.2]
& \err{-8.6}{0.1}[0.2] & \err{-8.7}{0.2} \\

\err{3.5}{0.4}[0.2]
& \err{3.7}{0.4}[0.3]
& \err{3.6}{0.3} & \err{3.7}{0.4}[0.3]
& \err{3.7}{0.5}[0.3] & \err{3.9}{0.5}[0.3] \\

\err{3.5}{0.4}
& \err{3.1}{0.2}
& \err{3.3}{0.5}[0.2]$^\dagger$ & \err{3.0}{0.2}
& \err{3.5}{0.5}[0.3]$^\dagger$ & \err{3.1}{0.2} \\

\hline

& & & & & \\

\err{0.16}{0.08}[0.05]
& \err{0.5}{0.4}[0.3]
& \err{2.6}{0.8}[0.7]$^\dagger$ & \err{0.15}{0.04}[0.03]
& \err{6}{2}$^\dagger$ & \err{0.5}{0.4}[0.2] \\

\err{3.6}{0.2}
& \err{4.4}{0.3}[0.2]
& \err{5.4}{0.3}[0.7] & \err{3.5}{0.3}[0.1]
& \err{5.4}{0.3}[0.8] & \err{4.4}{0.3}[0.2] \\

\err{900}{400}[200]
& \err{900}{300}
& \err{700}{400}[300] & \err{800}{500}[200]
& \err{700}{400}[300] & \err{900}{300} \\

\err{-5300}{300}[400]
& \err{-7300}{300}
& \err{6400}{300} & \err{-20200}{500}[400]
& \err{6400}{300} & \err{-7300}{300} \\

$-9.2$ & $-12.8$
& $-5.7$ & $-12.4$
& $-6.6$ & $-12.2$ \\

\hline

\multicolumn{2}{c}{8764.02 / 8659}
& \multicolumn{2}{c}{8767.38 / 8659}
& \multicolumn{2}{c}{8767.08 / 8659} \\

\hline
\end{tabular}
\vspace{2mm}
\parbox{\textwidth}{
\footnotesize
$^\dagger$ During the error estimation, $\log \xi$ for the same phase was fixed at its best-fit value.\par
$^{\ddagger}$ $\mathrm{p}$ indicates that the parameter is pegged at its upper or lower limit and replaces the uncertainty on that side.
}
\end{table*}

\subsubsection{Absorption lines}
\begin{figure}[t]
     \includegraphics[width=\linewidth]{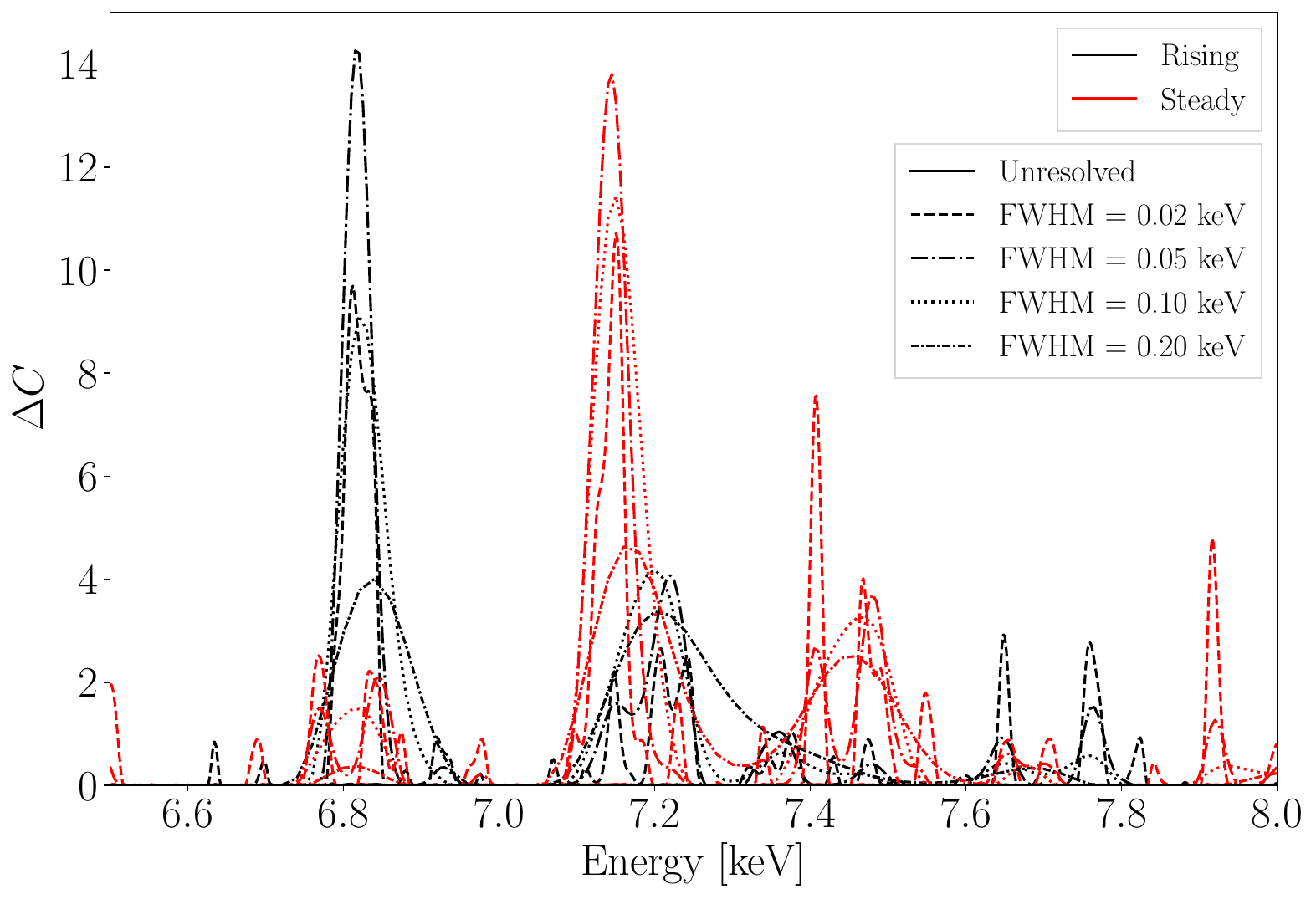}
     \caption{
          Gaussian line search results for the rising (black) and steady (red) phases. The different line styles correspond to different intrinsic line widths. {Alt text: A line plot showing the $\Delta C$-statistic as a function of energy for the rising (black) and steady (red) phases. The x-axis represents energy in keV, while the y-axis represents the change in $C$-statistic. Multiple curves are shown for different intrinsic line widths.}
     }
     \label{fig:observed_scan}
\end{figure}

{\label{subsubsec:absorption}}
We next search for absorption lines in the spectra. The most promising candidates are Fe \textsc{xxv} at $\SI{6.70}{keV}$ and Fe \textsc{xxvi} at $\SI{6.97}{keV}$ in the rest frame, as reported in many black hole X-ray binaries in outbursts. We perform a blind search for absorption lines over the $6.5\text{--}\SI{8.0}{keV}$ energy range, which corresponds to the line-of-sight blueshifted velocities of $v \approx (-0.03c,0.18c)$ for Fe \textsc{xxv} and $v\approx (-0.07c,0.14c)$ for Fe \textsc{xxvi}. This range includes the velocities of established disk winds and most tentative ultrafast-wind candidates in black hole X-ray binaries (e.g., \cite{king2012,miller2015a,pinto2026}). The search is conducted independently for the rising and steady phases. The null models are based on the best-fit broadband model described in \S\ref{subsubsec:broadband}. During the line search, the shapes of the baseline models are fixed at their best-fit solution, while their normalizations are allowed to vary. Gaussian line profiles with five fixed intrinsic widths, FWHM~$= 0, 0.02, 0.05, 0.10,$ and $\SI{0.20}{keV}$, spanning from unresolved to broad lines, are used. We use the Voigt line model {\tt line} in {\tt SPEX}, fixing the Lorentzian width to zero so that the line profiles reduce to pure Gaussian lines. The centroid-energy grid was sampled with step sizes of $0.002, 0.005, 0.010,$ and $\SI{0.020}{keV}$, respectively, corresponding to approximately one-tenth of the intrinsic FWHM for the resolved lines. For the unresolved profile, a step size of $\SI{0.001}{keV}$ was adopted to oversample the Resolve energy resolution. The line optical depth is restricted to non-negative values. Figure \ref{fig:observed_scan} shows the results of the line search, where the improvement in $C$-statistic ($\Delta C$) is plotted as a function of energy. The largest improvements in $\Delta C$ are $\Delta C = 14.3$ at $\SI{6.815}{keV}$ for the rising phase and $\Delta C = 13.8$ at $\SI{7.145}{keV}$ for the steady phase, both of which are achieved with the width of FWHM~$= \SI{0.05}{keV}$.

The $\Delta C$ values reported above do not by themselves provide the detection significance of the candidate features because random fluctuations may appear significant when multiple energies and line widths are examined, giving rise to the look-elsewhere effect (LEE). To account for this effect, we perform Monte Carlo simulations following the approach commonly adopted for X-ray spectral line searches (e.g., \cite{kosec2018,gu2025b}). Synthetic spectra are generated from the best-fit models and analyzed using the same setup and line-search procedure as for the observed spectra. For each simulation, the largest $\Delta C$ over all trial energies and the five adopted line widths is recorded. The simulations are repeated $10^4$ times for each phase, and the $p$-value is calculated as fractions of simulations producing a maximum $\Delta C$ equal to or larger than the observed value. The resulting $p$-values are $p = 0.021$ for the rising phase and $p = 0.027$ for the steady phase, corresponding to one-sided significances of $2.0\sigma$ and $1.9\sigma$, respectively. We therefore regard these features as tentative, with only marginal statistical significance.

For each tentative absorption-line feature, we apply a Gaussian absorption-line model to the spectra with the line energy, optical depth at line center, and line width to vary freely. The resulting parameters are $E=\err{6.82}{0.07}~\si{keV}$, $\tau_0=\err{0.05}{0.01}$, and FWHM~$=\err{0.05}{0.02}[0.01]~\si{keV}$ for the rising phase, and $E=\err{7.143}{0.009}~\si{keV}$, $\tau_0=\err{0.05}{0.02}[0.01]$, and FWHM~$=\err{0.06}{0.03}[0.02]~\si{keV}$ for the steady phase. Since only a single tentative absorption feature is present in each phase, its identification cannot be uniquely determined from the data alone. The feature at $\SI{6.82}{keV}$ in the rising phase corresponds to either Fe \textsc{xxv} He$\alpha$ at a blueshifted velocity of $v\approx \SI{5.2e3}{km.s^{-1}}~(0.017c)$ or Fe \textsc{xxvi} Ly$\alpha$ at a redshifted velocity of $v\approx \SI{6.5e3}{km.s^{-1}}~(0.022c)$, while the feature at $\SI{7.143}{keV}$ in the steady phase corresponds to either Fe \textsc{xxv} He$\alpha$ at a blueshifted velocity of $v\approx \SI{2.0e4}{km.s^{-1}}~(0.064c)$ or Fe \textsc{xxvi} Ly$\alpha$ at a blueshifted velocity of $v\approx \SI{7.5e3}{km.s^{-1}}~(0.025c)$. We caution, however, that uncertainties or limitations in the adopted reflection model could produce localized residuals in the Fe K band and may therefore affect the interpretation of these features.

\begin{figure*}[t]
     \begin{tabular}{cccc}
          \begin{minipage}{0.24\linewidth}
               \centering
               \includegraphics[width=\linewidth]{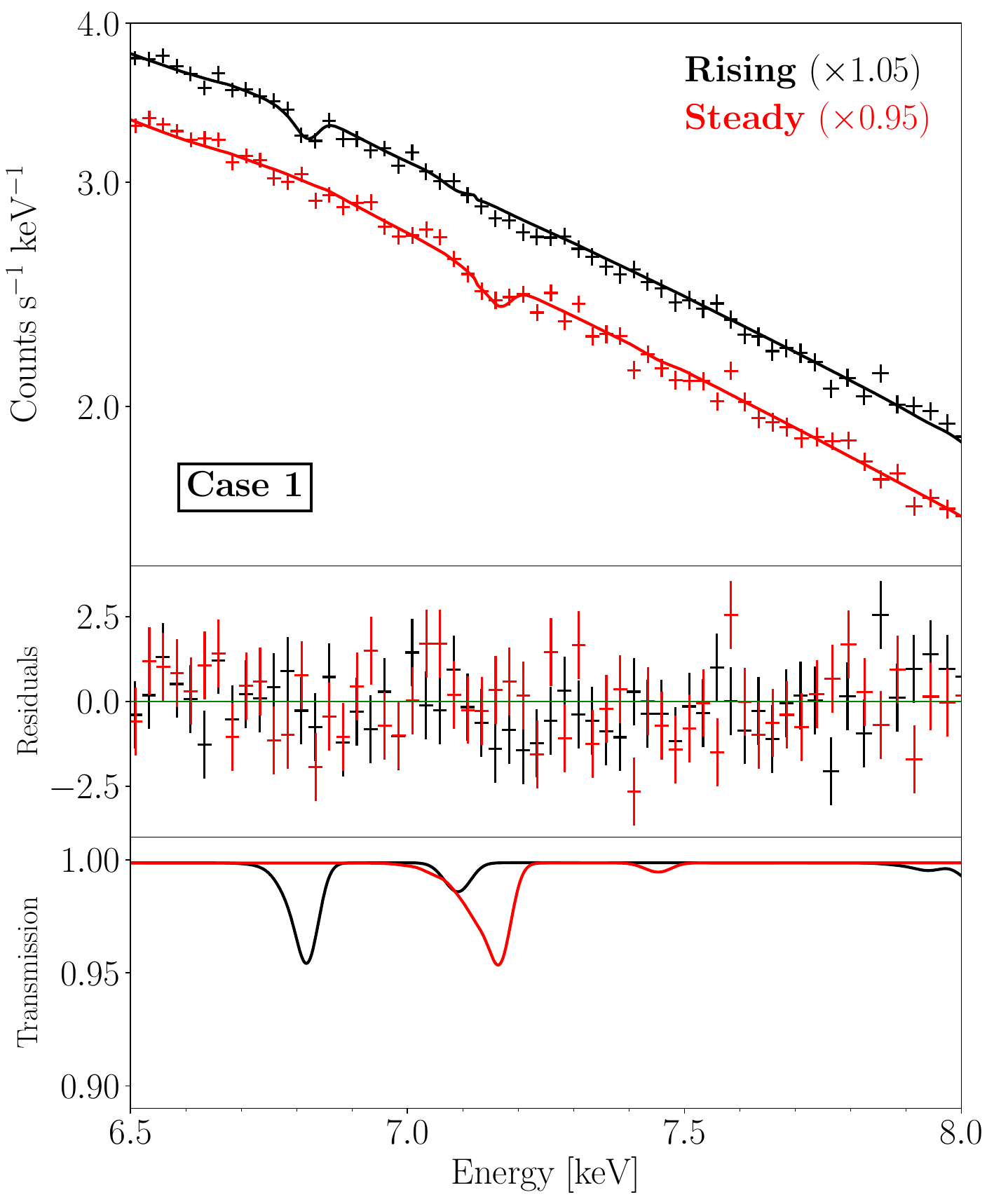}
          \end{minipage}
          \begin{minipage}{0.24\linewidth}
               \centering
               \includegraphics[width=\linewidth]{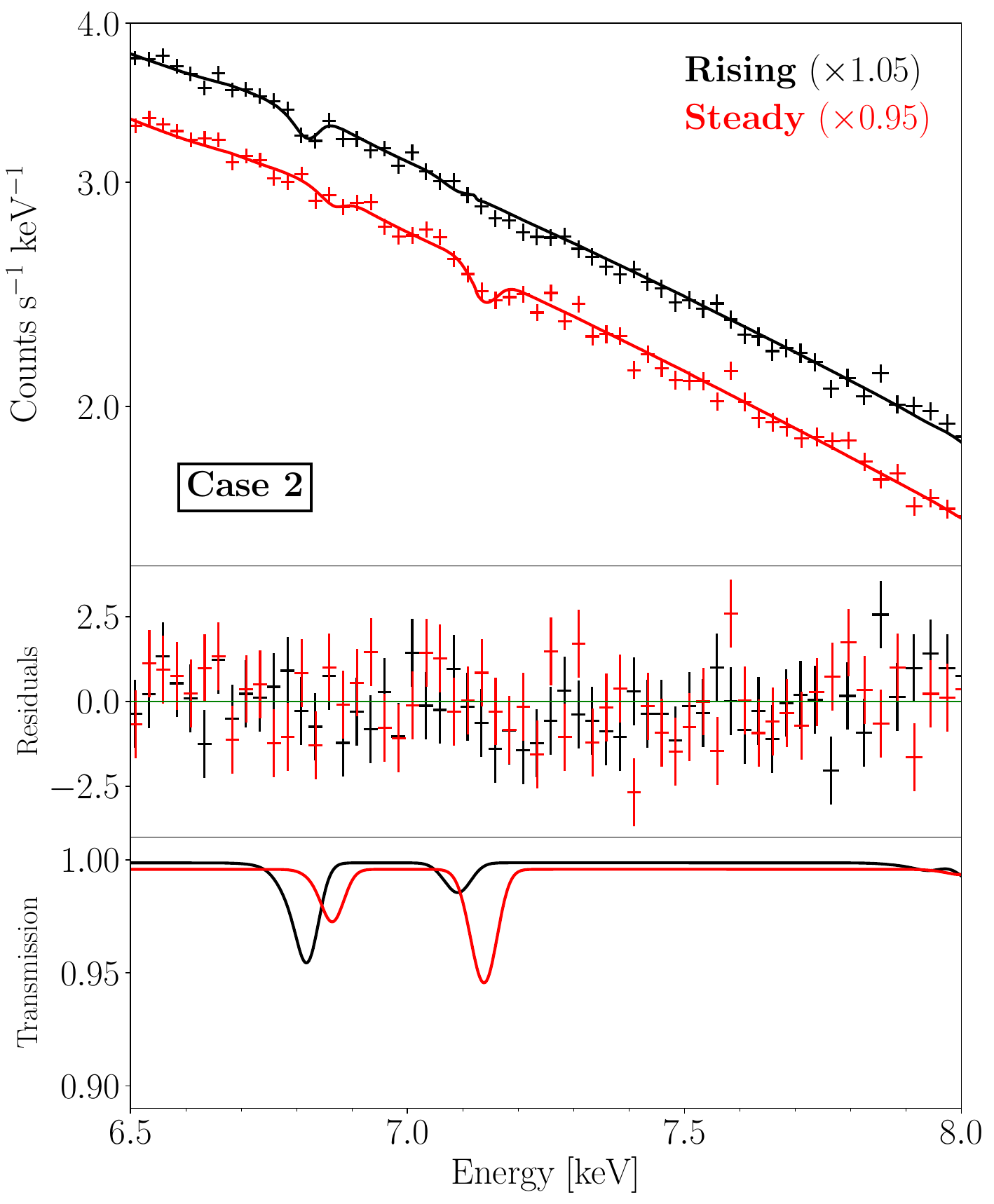}
          \end{minipage}
          \begin{minipage}{0.24\linewidth}
               \centering
               \includegraphics[width=\linewidth]{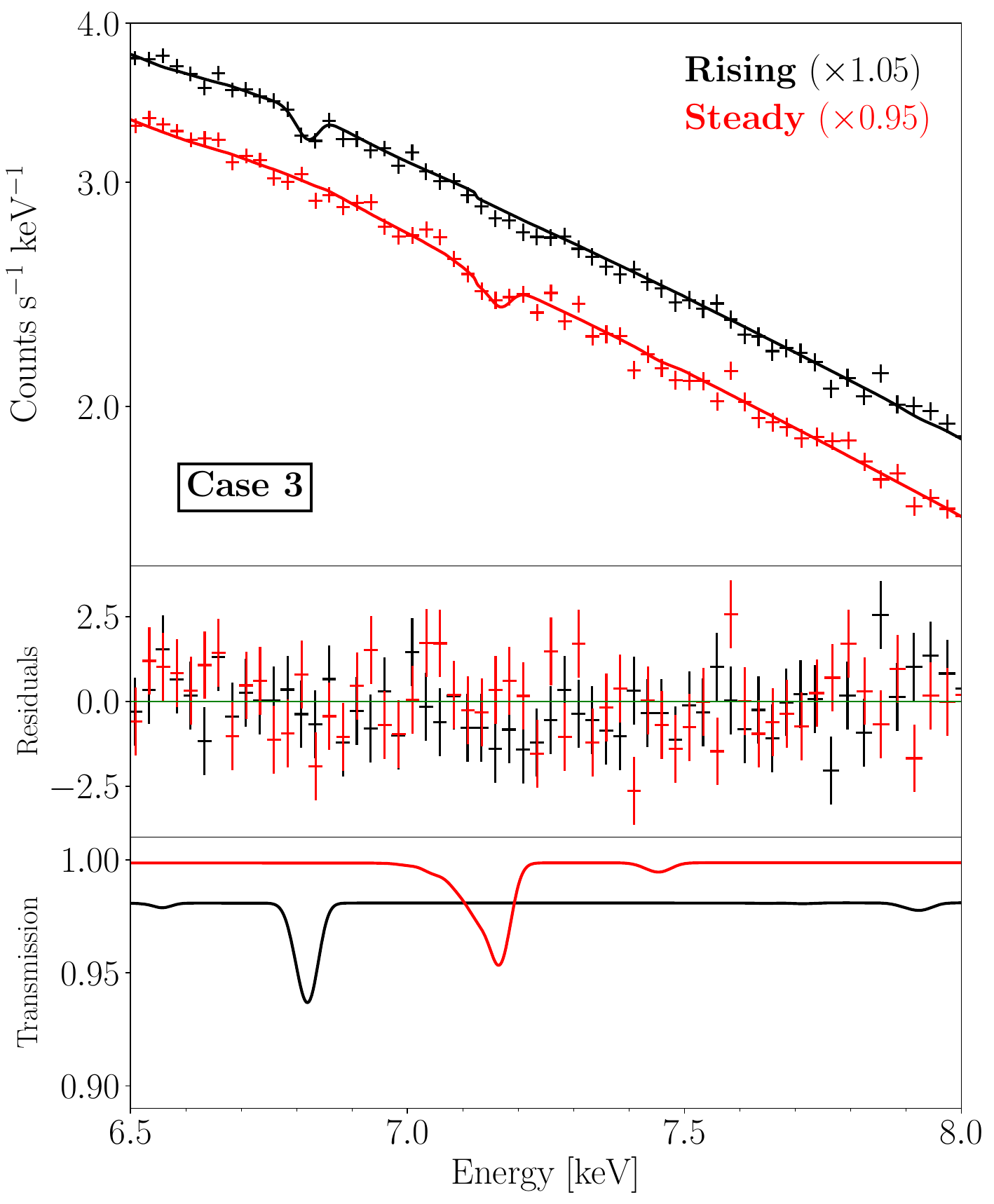}
          \end{minipage}
          \begin{minipage}{0.24\linewidth}
               \centering
               \includegraphics[width=\linewidth]{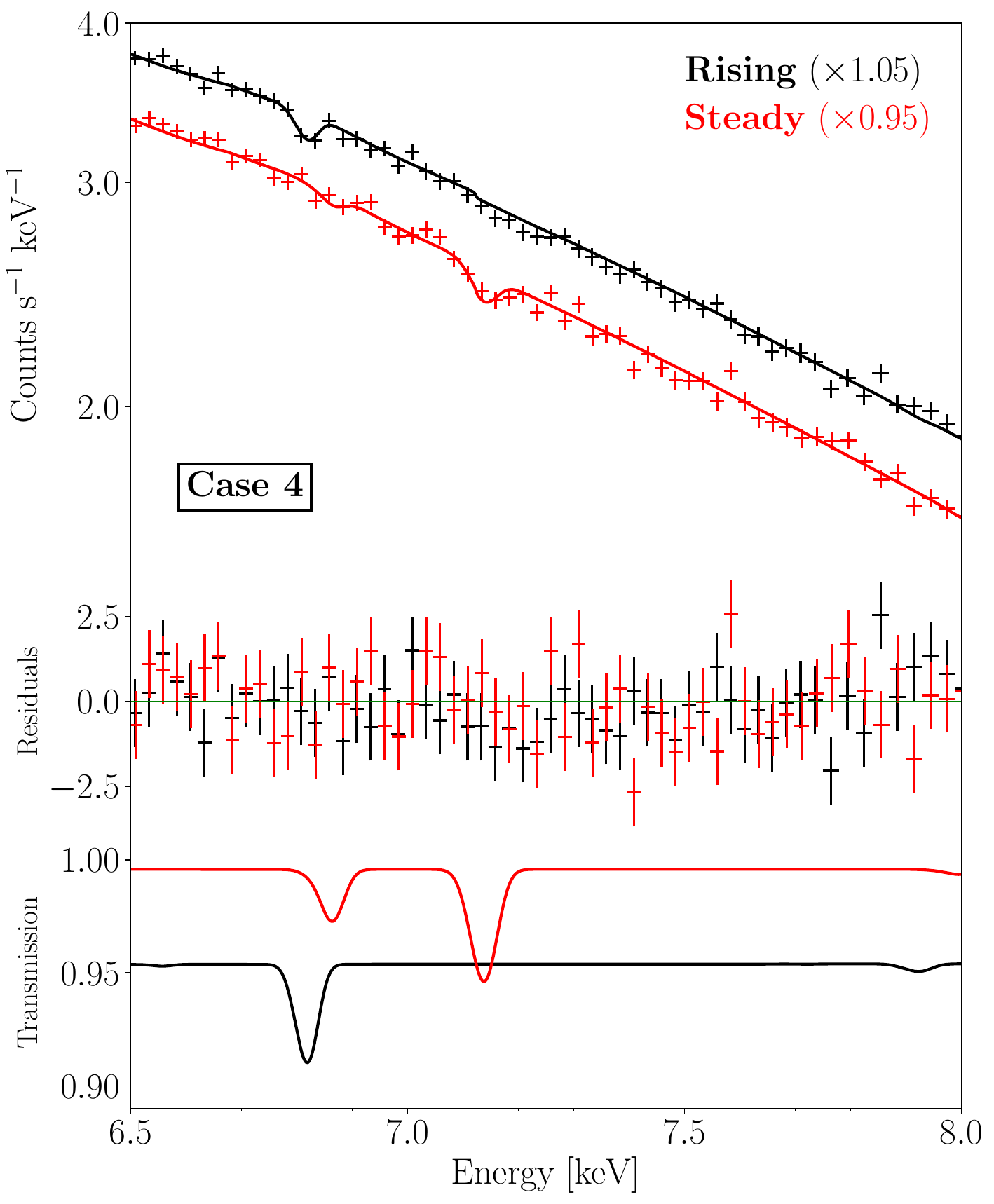}
          \end{minipage}
     \end{tabular}
     \caption{
          (Top) Zoomed-in spectra around the Fe K band ($6.5\text{--}\SI{8.0}{keV}$) for the rising (black) and steady (red) phases overlaid with the best-fit {\tt hot*pion*(pow*etau*etau+xillver*spei)} model for the four cases. The spectra are rebinned for visualization purposes. (Middle) Residuals expressed as (data $-$ model)/error. (Bottom) Transmission of the photoionized absorber, shown as the ratio of the model spectra with and without the {\tt pion} component. The case classifications (Cases 1--4, from left to right) correspond to those defined in Table \ref{tab:parameters}. Alt text: {Four sets of three panels for Cases 1--4. The top panels show scatter plots of the spectra with error bars and overlaid model curves. The middle panels show scatter plots of the residuals with error bars. The bottom panels show line plots of transmission.}
     }
     \label{fig:spectra_pion_absorption}
\end{figure*}

To investigate the physical properties of the features under the ionized-absorption interpretation, we replace the Gaussian absorption line of each phase with a photoionized plasma absorption component ({\tt pion} in SPEX, \cite{miller2015,mehdipour2016}). To ensure a realistic ionizing luminosity, the power law is bent to zero flux at low and high energies with cutoffs of $\SI{0.0136}{keV}$ and $\SI{300}{keV}$ using {\tt etau} in SPEX. The total model is expressed as {\tt hot*pion*(pow*etau*etau+xillver*spei)}. The additional free parameters are the hydrogen column density $N_{\rm H}$, the ionization parameter $\log \xi$, the root mean square velocity $\sigma_v$, and the line-of-sight velocity $v_z$. The iron abundance is fixed at the solar abundance. We then consider four cases corresponding to the possible identifications of the absorption features discussed above, using the corresponding velocity shifts and ionization parameters as initial values. With the addition of these components, we obtain similar $C$-statistics of $8763.68$, $8764.02$, $8767.38$, and $8767.08$ for $8659$ degrees of freedom for the four cases, respectively. The best-fit parameters are summarized in Table \ref{tab:parameters}. Figure \ref{fig:spectra_pion_absorption} shows the zoomed-in spectra around the Fe K band ($6.5\text{--}\SI{8.0}{keV}$) overlaid with the best-fit models for the four cases.

The improvement associated with the inclusion of the {\tt pion} component is assessed by removing it from the full model, refitting the data, and evaluating the resulting change in the fit statistic. We calculate the change in the Akaike information criterion (AIC; \cite{akaike1974}), defined as ${\rm AIC} = C + 2k$, where $C$ is the $C$-statistic of the fit and $k$ is the number of free parameters in the model. Lower AIC values indicate better model performance. The AIC provides a measure of the relative support for competing models while accounting for the trade-off between improved fit and increased model complexity \citep{burnham2004}. Models with $|\Delta {\rm AIC}| < 2$ are statistically comparable, $|\Delta {\rm AIC}| \geq 2$ provide substantial support for the lower-AIC model, and $|\Delta {\rm AIC}| \geq 10$ indicates that the higher-AIC model inadequately explains the data \citep{burnham2004}. Here, $\Delta {\rm AIC}$ is defined as AIC(full model) $-$ AIC(model without a given component). Negative $\Delta {\rm AIC}$ values therefore favor the inclusion of the component. The $\Delta {\rm AIC}$ values are broadly comparable among the four cases, ranging from $-5.7$ to $-9.2$ for the rising phase and from $-12.2$ to $-12.9$ for the steady phase, indicating that the models including the {\tt pion} component are preferred over those without it. We note, however, that the AIC does not explicitly account for the LEE and is therefore used here for model comparison rather than as a measure of the detection significance of the absorption features.

For all four cases, inclusion of the {\tt pion} component does not significantly change the parameters of the continuum and reflection components. The line widths are, as expected, similar among the four cases, and the line-of-sight velocities are consistent with those inferred from the Gaussian line fits. The column densities are generally of order $N_{\rm H} \sim \SI{e21}{cm^{-2}}$, except when the feature in the rising phase is identified as Fe \textsc{xxvi}, for which a higher column density of $N_{\rm H} \sim \SI{e22}{cm^{-2}}$ is obtained. The ionization parameters are consistent within the uncertainties when compared for the same phase and the same line identification.

These results are obtained assuming a solar iron abundance. The reflection component, however, suggests a sub-solar iron abundance of $A_{\rm Fe} \sim 0.6$. We therefore repeated the fits with the iron abundance of the \texttt{pion} component fixed to the best-fit value inferred from the reflection component. The fit quality remains nearly unchanged. For all four cases and in both phases, the best-fit ionization parameters obtained with the sub-solar iron abundance fall within the uncertainty ranges derived in the original analysis. The inferred column densities increase by factors of approximately $1.5\text{--}1.7$ in nearly all cases, consistent with the expected scaling from the decrease in iron abundance. The only exception is the rising phase of Case 4, for which the column density increases by a factor of $\sim 2.1$. Thus, the assumed iron abundance mainly affects the inferred column density and, consequently, the upper limit on the radial location of the absorber (\S \ref{subsec:physical_constraint}).

\section{Discussion} \label{sec:discussion}

\subsection{Summary of the Results}\label{subsec:summary_ofthe_results}

We have analyzed XRISM/Resolve spectra of the black hole X-ray binary GS 1354--645 taken during its 2026 outburst as a XRISM generic ToO target. At the time of the observation, the source was in the hard-intermediate state, as indicated by its location in the hardness-intensity diagram \citep{debnath2026b,belloni2010}. During the first half of the observation, the source flux gradually increased and its spectrum softened (rising phase). Both the flux and spectral hardness then remained nearly constant during the latter half (steady phase). The unabsorbed bolometric luminosities in $0.01\text{--}\SI{100}{keV}$ are estimated to be $L_{\rm bol} \approx \num{3.9e38}~d_{10}^2~\si{erg.s^{-1}}$ and $L_{\rm bol} \approx \num{5.1e38}~d_{10}^2~\si{erg.s^{-1}}$ for the rising and steady phases, respectively, where $d_{10} = d/(\SI{10}{kpc})$. Since the Eddington luminosity for a $10~M_\odot$ black hole is $L_{\rm Edd} = \SI{1.3e39}{erg.s^{-1}}$, these luminosities correspond to the Eddington ratios of $\lambda_{\rm Edd} \approx 0.31 d_{10}^2$ and $\lambda_{\rm Edd} \approx 0.40 d_{10}^2$ for the rising and steady phases, respectively. The assumed source distance would significantly affect the inferred luminosity and Eddington ratio.

Both spectra from the rising and steady phases are well described by a model consisting of a power law and a relativistic disk reflection component. The parameters of the reflection component are overall consistent between the two phases and with previously reported values in \citet{el-batal2016}. Of particular interest are the near-maximal black hole spin of $a\sim 0.998$ and the high inclination angle of $i\sim70^\circ$, both of which are consistent with the values inferred from observations of the same outburst with other X-ray satellites \citep{debnath2026b}.

Furthermore, we identify tentative absorption features at $\SI{6.82}{keV}$ with $2.0\sigma$ in the rising phase and $\SI{7.14}{keV}$ with $1.9\sigma$ in the steady phase, after accounting for the look-elsewhere effect. An absorption feature was also reported in a NuSTAR observation that overlapped both the rising and steady phases of the XRISM observation \citep{chatterjee2026}. The feature was measured at $7.33\pm \SI{0.76}{keV}$ with a width of $\sigma=0.26 \pm \SI{0.03}{keV}$. Both features found with Resolve at $\SI{6.82}{keV}$ and $\SI{7.14}{keV}$ fall within the uncertainty range of the NuSTAR line energy, suggesting that the NuSTAR and Resolve observations may have detected related absorption structures. If confirmed, GS 1354--645 would join the small number of black hole X-ray binaries showing Fe K absorption features in the hard or hard-intermediate state. Similar features have been reported in MAXI J1348--630 during the hard state at $\sim\SI{7.3}{keV}$, with widths of $\sigma \sim \SI{0.2}{keV}$ \citep{chakraborty2021}, and in EXO 1846--031 during the hard-intermediate state at $\sim \SI{7.2}{keV}$ with $\sigma \sim \SI{0.3}{keV}$. The features found in this work are substantially narrower, with $\sigma \sim \SI{0.02}{keV}$. As the identification of the marginally detected absorption features is ambiguous because only a single feature is present in each phase, we consider four possible cases corresponding to the two candidate identifications of each feature as Fe \textsc{xxv} or Fe \textsc{xxvi}. The four cases yield similar fit statistics and comparable $\Delta{\rm AIC}$ values. In the following, we discuss the physical implications of these absorbers.

\subsection{Physical constraints on the candidate absorbers}\label{subsec:physical_constraint}

We first constrain the characteristic spatial scales of the absorbers before considering their individual physical interpretations. The ionization parameter, column density, and line-of-sight velocity inferred from the spectral modeling are independent of the assumed source distance and can be used to derive these constraints. The constraints derived from the ionization state apply to both the blueshifted and redshifted interpretations, whereas those inferred from the observed velocity depend on whether the feature is interpreted as an outflow or an inflow.

An upper limit on the radial location of the absorber can be estimated from the ionization parameter, defined as
\begin{equation}
     \xi = \frac{L_{\rm ion}}{nR^2}, \label{eq:ionization_parameter}
\end{equation}
where $L_{\rm ion}$ is the ionizing luminosity in the $0.0136\text{--}\SI{13.6}{keV}$ band, $n$ is the number density of the gas, and $R$ is the distance of the absorber from the ionizing source. Using the definition of the column density $N_{\rm H}=n\Delta R$, where $\Delta R$ is the thickness of the absorber, $\xi$ can be rewritten as
\begin{equation}
     \xi = \frac{L_{\rm ion}}{N_{\rm H}R}\frac{\Delta R}{R}.
\end{equation}
Given the natural condition that $\Delta R/R < 1$, the upper limit on the radial location of the absorber can be written as
\begin{equation}
     R_{\rm max} = \frac{L_{\rm ion}}{N_{\rm H}\xi}. \label{eq:rmax}
\end{equation}
Since $L_{\rm ion} \propto d^2$, the upper limit scales as $R_{\rm max} \propto d^2$.

For the blueshifted interpretations, the observed outflow velocity can also be related to the local escape velocity. The radius at which the escape velocity is equal to the observed outflow velocity is given by 
\begin{align}
     R_{\rm esc} &= \frac{2GM}{v_{\rm out}^2} \nonumber \\
     &= \num{2.7e9}\qty(\frac{M}{\SI{10}{M_{\odot}}})\qty(\frac{v_{\rm out}}{\SI{e4}{km.s^{-1}}})^{-2}~\si{cm} \nonumber \\
     &= \num{1.8e3}\qty(\frac{v_{\rm out}}{\SI{e4}{km.s^{-1}}})^{-2}R_g, \label{eq:rmin}
\end{align}
where $R_g = GM/c^2$ is the gravitational radius. Assuming that the observed outflow velocity is comparable to or larger than the escape velocity at the launching radius, this provides a lower limit on the launching radius, which we denote as $R_{\rm min}$. Unlike $R_{\rm max}$, this constraint is independent of the assumed source distance. We note that $R_{\rm min}$ constrains the launching radius rather than the instantaneous location of the absorbing gas.

For the redshifted interpretation in which the shift is attributed to infalling material, the same gravitational velocity scale can be used to estimate a characteristic radius. Assuming free fall,
\begin{equation}
     v_{\rm in}=v_{\rm ff}=\sqrt{\frac{2GM}{R}},     
\end{equation}
gives
\begin{equation}
     R_{\rm ff}=\frac{2GM}{v_{\rm in}^2}.
\end{equation}
In contrast to $R_{\rm min}$ for the outflow interpretation, $R_{\rm ff}$ should be regarded as a characteristic radius under the free-fall assumption rather than as a lower limit.

For the outflow interpretations, these constraints can be compared with the characteristic radii expected for thermally driven disk winds. Compton heating can drive thermal winds from the outer regions of the accretion disk. The Compton temperature $T_{\rm IC}$ is determined by the shape of the ionizing spectrum and is given by
\begin{equation}
    T_{\rm IC}=\frac{\int E F_E \dd{E}}{4k_{\rm B}\int F_E \dd{E}},
\end{equation}
where $F_E$ is the energy spectrum of the ionizing source and $k_{\rm B}$ is the Boltzmann constant. Based on the best-fit spectral models, we estimate $T_{\rm IC} \approx \SI{1.1e7}{K}$ and $\SI{7.8e6}{K}$ for the rising and steady phases, respectively. We note, however, that the soft X-ray continuum is not constrained by the energy range analyzed here, and an additional disk component at lower energies could reduce the inferred Compton temperature. Therefore, these values should be regarded as approximate estimates. The corresponding Compton radii are $R_{\rm IC} = (10^{10}/T_{\rm IC,8})(M/M_\odot)\,\si{cm} \approx \SI{8.9e11}{cm}=\num{6.0e5}R_g$ for the rising phase and $R_{\rm IC} \approx \SI{1.3e12}{cm}=\num{8.7e5}R_g$ for the steady phase, where $T_{\rm IC,8}$ is the Compton temperature in units of $10^8$ K \citep{begelman1983}.

\begin{table*}
     \centering
     \caption{Parameters and radial constraints for the three outflow interpretations.}
     \label{tab:outflow_constraints}
     \begin{tabular}{lcccccc}\hline
     Identification & $v_{\rm out}$ & $N_{\rm H}$ & $\log\xi$ & $R_{\rm min}$ & $R_{\rm max}$ & $d(R_{\rm launch}=R_{\rm max})^\dagger$  \\
     & [\si{km.s^{-1}}] & [$\SI{e21}{cm^{-2}}$] & & [$R_g$]
     & [$R_g$] & [\si{kpc}] \\\hline
     6.815 keV / Fe \textsc{xxv} & \num{5.3e3} & 1.6 & 3.64 & \num{6.4e3} & $\num{3.3e7}d_{10}^2$ & 1.8 \\
     7.145 keV / Fe \textsc{xxvi} & \num{7.3e3} & 5.4 & 4.41 & \num{3.4e3} & $\num{2.3e6}d_{10}^2$ & 3.8 \\
     7.145 keV / Fe \textsc{xxv} & \num{2.0e4} & 1.5 & 3.47 & \num{4.4e2} & $\num{7.1e7}d_{10}^2$ & 1.6\\\hline
     \end{tabular}
     \vspace{1mm}
     \begin{flushleft}
          \footnotesize
          $^{\dagger}$The distance at which $R_{\rm launch}=R_{\rm max}$, calculated using the thermal-wind launching-radius relation for $L<L_{\rm crit}$ described in \S\ref{subsec:physical_constraint}. For smaller distances, $R_{\rm launch}$ exceeds $R_{\rm max}$.
     \end{flushleft}
\end{table*}

The launching of thermally driven winds also depends on the source luminosity. The characteristic wind-launching radius can be expressed as
\begin{align}
    R_{\rm launch}&=\begin{cases}
        0.2R_{\rm IC}, & L > L_{\rm crit}, \\
        0.2\qty(\dfrac{L}{L_{\rm crit}})^{-1}R_{\rm IC},
        & L < L_{\rm crit},
    \end{cases} \\
    L_{\rm crit}
    &\approx 0.09\qty(\frac{\SI{e7}{K}}{T_{\rm IC}})^{1/2}L_{\rm Edd},
\end{align}
where $L_{\rm crit}$ is the critical luminosity for efficient Compton heating \citep{tetarenko2020}. At luminosities below $L_{\rm crit}$, Compton heating becomes inefficient and the wind-launching radius increases. Conversely, as the luminosity approaches the Eddington limit, radiation pressure due to electron scattering reduces the effective gravity, allowing thermally driven winds to be launched from radii smaller than those predicted by the above prescription \citep{done2018}. For the rising and steady phases, we obtain $L_{\rm bol}/L_{\rm crit} \approx 3.6d_{10}^2$ and $4.0d_{10}^2$, respectively. At $d=\SI{10}{kpc}$, the luminosity therefore exceeds the critical luminosity in both phases, and the corresponding characteristic launching radii are $R_{\rm launch} = 0.2R_{\rm IC} \approx \SI{1.8e11}{cm}\approx\num{1.2e5}R_g$ and $\approx\SI{2.6e11}{cm}=\num{1.7e5}R_g$, respectively. Given the moderately high Eddington ratios of $\lambda_{\rm Edd} \approx 0.31$ and $0.40$, the actual launching radii may be smaller than these estimates. At $d=\SI{1}{kpc}$, in contrast, the luminosity is below $L_{\rm crit}$ in both phases, resulting in characteristic launching radii of $R_{\rm launch} = 0.2(L_{\rm bol}/L_{\rm crit})^{-1}R_{\rm IC} \approx \SI{5.0e12}{cm}\approx\num{3.4e6}R_g$ for the rising phase and $\approx\SI{6.5e12}{cm}\approx \num{4.4e6}R_g$ for the steady phase. These estimates provide a basis for assessing the physical plausibility of the individual absorber interpretations discussed below.

\subsection{Interpretation of the absorbers}\label{subsec:interpretation_of_the_absorbers}

\subsubsection{Blueshifted absorbers: outflow} \label{subsubsec:outflow}
Three of the four possible identifications correspond to an outflow: the $\SI{6.815}{keV}$ feature in the rising phase identified as Fe \textsc{xxv} He$\alpha$, and the $\SI{7.145}{keV}$ feature in the steady phase identified as either Fe \textsc{xxvi} Ly$\alpha$ or Fe \textsc{xxv} He$\alpha$. For a given identification, the inferred absorber parameters are consistent among the cases in which that identification is adopted (\S\ref{subsubsec:absorption} and Table \ref{tab:parameters}). We therefore use representative values for each identification to derive $R_{\rm min}$ and $R_{\rm max}$ from Equations (\ref{eq:rmax}) and (\ref{eq:rmin}). The adopted parameters and resulting radial constraints are summarized in Table \ref{tab:outflow_constraints}.

At $d=\SI{10}{kpc}$ or larger, $R_{\rm launch}$ lies between $R_{\rm min}$ and $R_{\rm max}$ for all three identifications. At smaller distances where $L_{\rm bol}<L_{\rm crit}$, however, $R_{\rm launch}$ increases as $(L_{\rm bol}/L_{\rm crit})^{-1}$, while $R_{\rm max}$ decreases as $d^2$. Consequently, $R_{\rm launch}$ exceeds $R_{\rm max}$ below a certain distance. The corresponding distances are also listed in Table \ref{tab:outflow_constraints}. Thus, the absorber locations are compatible with thermal-wind launching except at the lower end of the reported distance range \citep{gandhi2019}.

Although the inferred radii are consistent with the thermal-wind scenario, the observed outflow velocities are higher than those obtained for thermal-radiative winds in radiation-hydrodynamic simulations ($\lesssim \SI{2.0e3}{km.s^{-1}}$; \cite{tomaru2019}). This suggests that thermal and radiative driving alone may not fully account for the observed velocities. Radiation line driving is also unlikely to be effective because the ionization parameters are $\log \xi > 3.0$ for all three outflow interpretations \citep{proga2003}. Magnetic driving provides one possible additional or alternative mechanism, as MHD winds can reach velocities of a few times the Keplerian velocity at the launching radius and may therefore account for the observed velocities (e.g., \cite{datta2024}). For example, at $R=10^3R_g$, the Keplerian velocity is $\sim\SI{9.5e3}{km.s^{-1}}$.

\subsubsection{Redshifted absorber: inflow or gravitational redshift}
The remaining identification corresponds to the $\SI{6.815}{keV}$ feature in the rising phase identified as Fe \textsc{xxvi} Ly$\alpha$, with a redshift corresponding to $v_{\rm in} \approx \SI{6.4e3}{km.s^{-1}}$. This redshift can have either a kinematic or gravitational origin.

If interpreted kinematically, the feature can arise from material moving toward the black hole. Under the free-fall assumption described in \S\ref{subsec:physical_constraint}, the observed velocity corresponds to a characteristic radius of $R_{\rm ff} \approx \num{4.4e3}R_g$. One possible physical interpretation is fallback of material that was launched but failed to escape as a wind. Such failed-wind scenarios have been discussed for redshifted absorption features in other X-ray binaries \citep{miller2014,miller2025a,matsunaga2026}.

Alternatively, the observed shift may arise from gravitational redshift. The measured shift corresponds to $z = v/c \approx 0.021$. At a radius $R$, the gravitational redshift is given by $z_{\rm grav} = GM/(c^2R)$. In addition, if the absorber is in Keplerian motion, the transverse Doppler effect contributes $z_{\rm TDE} = GM/(2c^2R)$, giving a total redshift of $z_{\rm tot} = 3GM/(2c^2R)$ \citep{trueba2022}. The observed redshift then corresponds to $R \approx 70 R_g$.

\subsection{Evolution of the absorption features}
Based on the absorber interpretations discussed above, we first examine whether the features observed in the rising and steady phases can be attributed to the same physical absorber.

\subsubsection{Can the two phases be explained by the same absorber?}

In Case 1, the outflow velocity increases from $\sim\SI{5.3e3}{km.s^{-1}}$ to $\sim\SI{2.0e4}{km.s^{-1}}$ between the two phases, requiring an average acceleration of $\sim\SI{110}{m.s^{-2}}$ over the $\sim\SI{130}{ks}$ interval. If sustained over each phase duration, such acceleration would produce a velocity change of $\sim\SI{1.5e4}{km.s^{-1}}$, far exceeding the observed velocity dispersion of $\approx\SI{9.0e2}{km.s^{-1}}$. An impulsive acceleration episode could avoid this difficulty. Such an episode has been suggested for a UFO in the AGN NGC 3783, where the acceleration coincided with a soft X-ray/UV flare, possibly driven by magnetic reconnection \citep{gu2025b}. However, no comparable flare-like variability is seen during our observation.

In Case 2, the outflow velocity increases from $\sim\SI{5.3e3}{km.s^{-1}}$ to $\sim\SI{7.3e3}{km.s^{-1}}$. Even if the absorber moved outward at a constant velocity of $\SI{5.3e3}{km.s^{-1}}$, it would travel $\sim\SI{6.9e13}{cm}\approx\num{4.7e7}R_g$ over the $\sim\SI{130}{ks}$ interval between the two phases. For the absorber to remain within the steady-phase upper limit of $R_{\rm max}\approx\num{2.3e6}d_{10}^2R_g$ would therefore require $d_{10}^2\gtrsim 20$. This corresponds to an implausibly high Eddington ratio of $\lambda_{\rm Edd} = 0.40d_{10}^2\gtrsim 8$.

In Cases 3 and 4, the rising-phase feature is redshifted, whereas the steady-phase feature corresponds to an outflow. If the redshift is interpreted kinematically, the same material would have to reverse its motion from an inflow of $\sim\SI{6.4e3}{km.s^{-1}}$ to an outflow of $\sim\SI{2.0e4}{km.s^{-1}}$ or $\sim\SI{7.3e3}{km.s^{-1}}$, corresponding to velocity changes of $\sim\SI{2.6e4}{km.s^{-1}}$ and $\sim\SI{1.4e4}{km.s^{-1}}$, respectively. If the redshift instead has a gravitational origin, the same absorber would have to evolve from material located at $\sim70R_g$ into a blueshifted outflow. Thus, in either case, the same-absorber interpretation requires substantial dynamical evolution.

Taken together, these considerations make the same-absorber interpretation unlikely in all four cases.

\subsubsection{Distinct-absorber scenarios}
Given the difficulties with the same-absorber interpretation, we next consider scenarios involving distinct absorbers that cross our line of sight at different times. A similar geometrical interpretation involving an inhomogeneous disk wind has been proposed for the variable Fe K absorption observed in H 1743--322 \citep{miller2006a}. Other mechanisms could also account for the appearance and disappearance of absorption lines. The gas could become overionized while remaining along the line of sight, but this appears unlikely given the modest change in ionizing luminosity between the two phases. Changes in the wind density distribution itself could also cause different absorbing regions to dominate at different times \citep{fukumura2021}, although constraining such changes requires absorption lines from multiple ions spanning a range of ionization states. Here, we focus on absorbers moving into and out of our line of sight.

\paragraph{Two outflowing absorbers} 
In Case 1, the two absorbers have comparable ionization parameters and column densities but substantially different outflow velocities. Assuming that the outflow velocity scales with the Keplerian velocity at the launching radius \citep{datta2024}, the velocity ratio implies a factor of $\sim14$ difference in launching radius. Taking these radii as characteristic scales of the absorber locations, Equation (\ref{eq:ionization_parameter}) implies a density contrast of $\sim420$, accounting for the changes in $\xi$ and $L_{\rm ion}$ between the two phases. This is much larger than the factor of $\sim20$ expected for a density profile of $n\propto r^{-1.2}$, as adopted in the self-similar MHD wind model of \citet{fukumura2017}. These considerations suggest that a simple self-similar MHD wind with a common density profile across the two phases cannot readily account for the large velocity difference between the two absorbers.

In Case 2, the steady-phase absorber has higher ionization, column density, and outflow velocity than the rising-phase absorber. This is consistent with a natural MHD disk-wind configuration in which faster and more highly ionized gas originates at smaller radii. Quantitatively, the velocity ratio implies a factor of only $\sim1.9$ difference in launching radius. The inferred density ratio of $\sim0.9$ is also broadly consistent, given the uncertainties, with the factor of $\sim2.2$ expected from the density profile of \citet{fukumura2017}.

\paragraph{Redshifted and outflowing absorbers}
The disappearance of the redshifted feature observed in the rising phase can be explained by inflowing material moving out of the line of sight, possibly associated with a failed wind \citep{cuneo2020}. In contrast, a gravitationally redshifted absorber, if relatively static, would require rapid changes in ionization or covering fraction to explain the disappearance, making this interpretation less likely. We therefore focus on the inflow interpretation. The steady-phase absorption is attributed to a separate outflowing structure that moves into our line of sight during that phase.

In Case 3, the inflowing and outflowing absorbers have markedly different velocities and plasma properties. In Case 4, by contrast, the two absorbers have comparable characteristic radial scales ($R_{\rm ff}\approx\num{4.4e3}R_g$ and $R_{\rm esc}\approx\num{3.4e3}R_g$) and ionization parameters. Although their best-fit column densities differ by approximately an order of magnitude, the strong degeneracy between $N_{\rm H}$ and $\xi$ limits the significance of this difference. These properties may indicate dynamically connected inflowing and outflowing material associated with the disk wind. 

Overall, Cases 2 and 4 offer relatively straightforward interpretations involving distinct outflows and dynamically connected inflow--outflow structures, respectively. However, the marginal significance and ambiguous identifications of the features prevent firm conclusions.

\section{Conclusion}\label{sec:conclusion}
In this study, we present a time-resolved spectral analysis of the black hole X-ray binary GS 1354--645, observed with XRISM as a generic ToO target during its 2026 outburst, when the source was in the hard-intermediate state. The source flux gradually increased during the first half of the observation, while it remained nearly constant in the latter half. The spectral hardness decreased as the flux increased.

The broadband spectra show the presence of a disk reflection component, consistent with previous observations. Spectral modeling indicates a nearly maximal black hole spin ($a \lesssim 1$) and a high inclination angle ($i \approx \ang{73}$), in agreement with \citet{el-batal2016} and with recent results obtained from other X-ray observations of the same outburst \citep{debnath2026b}.

We also find tentative absorption features at $\SI{6.82}{keV}$ with $2.0\sigma$ significance in the rising phase and $\SI{7.14}{keV}$ with $1.9\sigma$ significance in the steady phase after accounting for the look-elsewhere effect. If confirmed, this finding would add a new case to the limited number of black hole X-ray binaries with absorption features in the hard or hard-intermediate state.

Several possible interpretations of the absorption features are considered, including outflows, inflows, and gravitationally redshifted absorbers. Among these possibilities, interpretations involving distinct outflowing structures or dynamically related inflowing and outflowing material provide plausible physical pictures. If confirmed, these features would provide valuable constraints on the dynamics of the still poorly explored plasma environment during the early phase of the outburst. Further observations will be important for establishing their reality and clarifying their physical origin.

\begin{ack}
We express our gratitude to all those who contributed to the XRISM mission. D.M. acknowledges support by the JST SPRING program (grant number: JPMJSP2108). This work was supported by JSPS KAKENHI grant numbers 26KJ0715 and 23K25907. During the preparation of this manuscript, the authors used ChatGPT (OpenAI, GPT-5.6, 6.1) to improve English wording, clarity, and organization and to assist with literature searches. The authors directed the use of these tools, verified the cited sources, and reviewed and revised the material incorporated into the manuscript. The authors take full responsibility for the final content.
\end{ack}

\bibliography{gs1354}
\bibliographystyle{aasjournal}

\end{document}